\documentclass[journal]{IEEEtran}
\usepackage{graphicx} 
\usepackage[margin=1in]{geometry}
\usepackage{amsmath,amssymb}
\usepackage{inputenc}
\usepackage{xcolor}
\usepackage{comment}
\usepackage{caption}
\usepackage{bbm}
\usepackage{multirow}
\usepackage{stfloats}
\usepackage[caption = false]{subfig}
\usepackage{algorithm}
\usepackage{algpseudocode}
\usepackage{makecell,multirow}
\usepackage{url} 
\usepackage{balance}
\algdef{SE}[SUBALG]{Indent}{EndIndent}{}{\algorithmicend\ }
\algtext*{Indent}

\begin{document}
\title{Cross-Domain Equalization for CP-OFDM Using Two-Dimensional Reservoir Computing}
\author{\IEEEauthorblockN{Vineetha Yogesh and Robert Calderbank \textit{Life Fellow}, IEEE}\\
\thanks{The authors are with the Department of Electrical and Computer Engineering, Duke University, Durham, NC, 27708, USA (email: \{vineetha.yogesh, robert.calderbank\}@duke.edu).}}
\maketitle
\begin{abstract}
Recently, reservoir computing (RC) has emerged as a framework for lightweight online neural receive processing in cyclic prefix orthogonal frequency division multiplexing (CP-OFDM), with a linear readout trained from over-the-air pilots. Doppler-induced time selectivity produces within-symbol channel variation and rapid evolution in the time-frequency (TF) domain, while the delay-Doppler (DD) representation remains approximately fixed over the frame. In this paper, we propose cross-domain equalization for CP-OFDM that combines DD feature extraction with TF pilot-based readout training, enabling frame-wise equalization with a single set of readout weights. It uses a two-dimensional RC (2D-RC) as a receiver-side processing scheme that retains the conventional CP-OFDM transmitter. We derive the DD-domain input-output relation for CP-OFDM with fractional delays and Dopplers and establish the connection between circular DD filtering and TF equalization. 
The proposed receiver combines novel two-sided circular DD windowing with a complex-valued 2D reservoir, with delay and Doppler spans guided by the channel delay spread and a fractional-Doppler energy bound, respectively. Simulations over the 3GPP TDL-C channel, with maximum Doppler up to $20\%$ of the subcarrier spacing, show that the proposed receiver performs on par with one-tap minimum mean square error (MMSE) equalization using estimated channel state information (CSI) at low Doppler. As the Doppler increases, its gain over one-tap MMSE grows, and its performance stays close to that of one-tap MMSE with perfect CSI. It also outperforms a time-domain one-dimensional RC (1D-RC) receiver as the Doppler increases, with lower complexity.
\end{abstract}

\section{Introduction}
\label{intro}

Cyclic prefix orthogonal frequency division multiplexing (CP-OFDM) underpins widely deployed wireless systems, making receiver-side advances that retain its waveform particularly valuable. In high-mobility channels, Doppler rotates the phase of each path from one OFDM symbol to the next\textcolor{black}{, so that the channel on each subcarrier evolves across the frame. Within each symbol, it also introduces inter-carrier interference (ICI).} Recovering the transmitted symbols then requires tracking the channel evolution across the frame from limited pilots. This motivates receivers that learn the equalization directly from observations and improve detection within the established CP-OFDM framework.

Neural receivers learn the observation-to-symbol mapping directly from training symbols, and their adaptation must accommodate changing propagation conditions using limited over-the-air pilots. Reservoir computing (RC)~\cite{mosleh_rc_mimo_ofdm}, commonly realized through echo state networks, provides a framework for learning under these constraints. A fixed recurrent network generates features from the received observations, and only a linear readout is trained using least squares, which substantially reduces the number of trainable parameters compared to fully trained recurrent neural networks.

\textcolor{black}{One-dimensional RC (1D-RC) receivers, which use time-domain recurrence with windowed observations, have been developed for OFDM and multiple-input multiple-output (MIMO)-OFDM systems~\cite{mosleh_rc_mimo_ofdm,zhou_wesn,zhou_rcnet}, including the windowed echo state network of~\cite{zhou_wesn}.} The linear reservoir and the windowed inputs admit infinite and finite impulse response filter interpretations, respectively, which has motivated configuring reservoir weights using channel statistics~\cite{jere_wcl_theory,jere_xai_rc,khan2026skiprnn}\textcolor{black}{, including for single-input single-output (SISO) OFDM~\cite{jere_milcom23}, which is the setting of this work.} The readout training has also been extended with decision-directed recursive least squares (RLS) updates using detected symbols~\cite{xu_detect_to_learn,li_mm_structnet}.

While the channel varies rapidly in the time-frequency (TF) domain, its delay-Doppler (DD) representation remains approximately fixed over a frame when the path gains, delays, and Dopplers remain approximately constant, and its temporal variation appears as a circular convolution along the Doppler dimension. This property underlies orthogonal time frequency space (OTFS) modulation. RC equalization for OTFS was introduced in~\cite{zhou2022otfs}. A two-dimensional RC (2D-RC) receiver with DD-domain windowing, circular padding, and recurrence along delay and Doppler was subsequently developed in~\cite{xu_2drc_otfs,xu_2d_filtering_otfs}, with output alignment obtained through forget-length searches along both dimensions. DD-domain processing has also been applied to conventional OFDM through DD-assisted TF equalization~\cite{ma_dd_a_ofdm}, cross-domain channel estimation and refinement~\cite{nie_cross_domain,nie_dd_refinement}, and channel estimation from data transmissions~\cite{mehrotra_data_dd}. \textcolor{black}{These works use the DD structure of OFDM to estimate the channel. We instead use it to learn the equalizer directly from pilots, without explicit channel estimation.}

In this work, we propose cross-domain equalization for CP-OFDM using 2D-RC. Feature extraction takes place in the DD domain, while readout training and symbol recovery take place in the TF domain. This distinction is central to CP-OFDM: information symbols and pilots occupy the TF grid, so DD-domain features must connect to the known TF pilots and recover the original transmitted symbols. The receiver gets the DD observations by applying a discrete Fourier transform across the CP-removed OFDM symbols, preserving the conventional transmitter. We consider a maximum Doppler $\nu_{\max}$ of $1\%$ to $20\%$ of the subcarrier spacing $\Delta f$. The existing RC receivers for OFDM have been evaluated with a maximum Doppler of up to $50$~Hz~\cite{zhou_wesn} or a user speed of $30$~km/h~\cite{xu_detect_to_learn}, the configured SISO-OFDM receivers at a user speed of $5$~km/h at $3.5$~GHz~\cite{jere_xai_rc}, while~\cite{jere_milcom23} does not state the Doppler, and RC receivers for OTFS at $\nu_{\max}/\Delta f\approx0.037$~\cite{zhou2022otfs,xu_2drc_otfs}.

We derive the DD-domain input-output relation for fractional delays and Dopplers\textcolor{black}{. Under its shift-invariant approximation, circular DD filtering corresponds to TF equalization, in which a shared set of DD filter coefficients produces an equalizer response that varies across subcarriers and OFDM symbols.} This connection provides the signal-processing basis for learning a frame-wise readout from DD-domain features.
The proposed receiver combines novel two-sided circular windowing along delay and Doppler with a complex-valued 2D reservoir. \textcolor{black}{The window spans follow from the spread of the DD channel kernel. Since the window collects the observations on both sides of each DD bin, the readout output at a bin directly estimates the symbol transmitted at that bin, and no search over the forget length, which sets the output delay in~\cite{zhou_wesn,xu_2drc_otfs}, is needed. Windowed observations and reservoir states are transformed to the TF domain, where a shared linear readout is trained once per frame by regularized least squares on scattered lattice pilots, as in LTE and DVB-T~\cite{3gpp36211,etsi300744,coleri2002}.}

\textcolor{black}{While 1D-RC receivers have been developed extensively, the DD-domain view of CP-OFDM for neural receive processing is at an early stage. The scope of this work is therefore foundational: we examine how CP-OFDM appears in the DD domain and develop a receiver that builds directly on this representation. Refinements developed for 1D-RC receivers, such as channel-informed weight configuration is complementary to the proposed receiver and is left for future work.}

The contributions of this paper are summarized as follows:
\begin{itemize}
\item We derive the CP-OFDM delay-time and DD-domain input-output relations for fractional delays and Dopplers, identifying circular DD structure and the within-symbol phase dependence. We establish the connection between circular DD filtering and TF equalization under the shift-invariant approximation.
\item We develop a 2D-RC receiver with two-sided circular windowing and complex-valued recurrent states. The channel delay spread guides the delay span and a fractional-Doppler energy bound guides the Doppler span\textcolor{black}{, so that the readout output at each DD bin directly estimates its symbol without a forget-length search}.
\item We formulate cross-domain pilot-based learning, transforming DD features to the TF domain and training a shared linear readout once per frame. We also relate the lattice-pilot spacing to the delay-window span.
\item We evaluate the receiver over the 3GPP TDL-C doubly-selective fading channel. The proposed receiver performs on par with the one-tap MMSE receiver at low Doppler and outperforms it, with a gain that grows as the Doppler increases\textcolor{black}{, while its performance stays close to that of one-tap MMSE with perfect channel state information (CSI)}. It also outperforms \textcolor{black}{the 1D-RC receiver of~\cite{zhou_wesn} as the Doppler increases, at lower complexity.}
\end{itemize}
The rest of the paper is organized as follows. Section~\ref{sec:system} presents the CP-OFDM system model, and Section~\ref{sec:dd} derives its DD-domain representation. Section~\ref{sec:2drc} develops the proposed 2D-RC receiver and cross-domain equalization procedure. Section~\ref{sec:results} presents the simulation results and the complexity comparison, and Section~\ref{conclusion} concludes the paper.

\section{CP-OFDM system model}
\label{sec:system}
Consider a cyclic prefix orthogonal frequency division multiplexing (CP-OFDM) system with $M$ subcarriers. Let $B$ denote the transmission bandwidth, $T_s=1/B$ the sampling interval, and $\Delta f=B/M$ the subcarrier spacing. An OFDM frame comprises $N$ OFDM symbols. Data symbols $X[m,n]$, drawn from the constellation alphabet $\mathbb{A}$, are placed on an $M\times N$ time-frequency (TF) grid, where $m\in\{0,1,\cdots,M-1\}$ is the subcarrier index and $n\in\{0,1,\cdots,N-1\}$ is the OFDM symbol index. Each OFDM symbol is transformed to the delay-time (DT)\cite{bello1963} domain using an $M$-point inverse discrete Fourier transform (IDFT) as
\begin{equation}
x[k,n]=\frac{1}{\sqrt{M}}\sum_{m=0}^{M-1}X[m,n]\,e^{j2\pi\frac{mk}{M}},
\label{eq:idft}
\end{equation}
where $k\in\{0,1,\cdots,M-1\}$ is the delay index within the $n$th OFDM symbol. 
The useful OFDM symbol duration is $T=MT_s=1/\Delta f$. To prevent inter-symbol interference (ISI), each OFDM symbol is preceded by a cyclic prefix (CP) of $N_{\mathrm{CP}}$ samples, chosen such that
\begin{equation}
N_{\mathrm{CP}} \geq \left\lceil \frac{\tau_{\max}}{T_s} \right\rceil,
\label{eq:ncp}
\end{equation}
where $\tau_{\max}$ denotes the delay spread of the channel. Adding the CP gives the CP-extended OFDM symbol
\begin{equation}
\tilde{x}[k,n]=x\big[(k-N_{\mathrm{CP}})_M,\,n\big],
\label{eq:cp}
\end{equation}
where $k\in\{0,1,\cdots,M+N_{\mathrm{CP}}-1\},$ and $(\cdot)_M$ denotes modulo $M$, so that the first $N_{\mathrm{CP}}$ samples of $\tilde{x}[k,n]$ are copies of the last $N_{\mathrm{CP}}$ samples of $x[k,n]$. The duration of each CP-OFDM symbol is therefore $T_{\mathrm{CP}}=(M+N_{\mathrm{CP}})T_s$. The CP-extended OFDM symbols are serialized to obtain the transmit discrete time domain (TD) signal
\begin{equation}
x[q]=\tilde{x}[k,n],\quad q=n(M+N_{\mathrm{CP}})+k,
\label{eq:ps}
\end{equation}
where $q$ is the TD sample index.

The samples $x[q]$ are transmitted by mounting on a band-limiting transmit pulse $g_{\mathrm{tx}}(t)$ of bandwidth $B$, as $s(t)=\sum_q x[q]\,g_{\mathrm{tx}}(t-qT_s)$. The signal $s(t)$ passes through a linear time-varying (LTV) channel with $P$ paths, and the received signal is~\cite{bello1963,tse2005}
\begin{equation}
r(t)=\sum_{p=1}^{P}h_p\,e^{j2\pi\nu_p t}\,s(t-\tau_p)+w(t),
\label{eq:rt}
\end{equation}
where $h_p$, $\tau_p$ and $\nu_p$ are the gain, delay and Doppler of the $p$th path, respectively, and $w(t)$ is additive white Gaussian noise. The receiver filters $r(t)$ with a receive filter $g_{\mathrm{rx}}(t)$ matched to $g_{\mathrm{tx}}(t)$ and samples it at $t=qT_s$. For ideal band-limited pulse shaping with matched filtering, the combined pulse $g_{\mathrm{rx}}(t)\star g_{\mathrm{tx}}(t)$ is $\mathrm{sinc}(Bt)$. In practice, since, $\nu_p\ll B$, the Doppler phase is nearly constant over the pulse duration, which gives the discrete-time LTV input-output relation, \cite{schniter2004}
\begin{equation}
y[q]=\sum_{p=1}^{P}h_p\,e^{j2\pi\nu_pqT_s}\sum_{q'}x[q']\,\mathrm{sinc}\Big(q-q'-\frac{\tau_p}{T_s}\Big)+w[q],
\end{equation}
where $w[q]$ is the sampled noise with variance $\sigma^2$.
Setting $k''=q-q'$ and keeping the $L$ taps that contain the significant part of the sinc gives~\cite{schniter2004}
\begin{equation}
y[q]=\sum_{k''=0}^{L-1}h[q,k'']~x[q-k'']+w[q],
\label{eq:ltv}
\end{equation}
\begin{equation}
h[q,k'']=\sum_{p=1}^{P}h_p~e^{j2\pi\nu_p qT_s}~\mathrm{sinc}\left(k''-\frac{\tau_p}{T_s}\right).
\label{eq:hqd}
\end{equation}
When $\tau_p/T_s$ is an integer, each path occupies a single tap. When $\tau_p/T_s$ is fractional, as in practical channels, each path spreads over multiple delay taps with amplitude decaying as $1/|k''-\tau_p/T_s|$. The number of taps $L$ is therefore the delay spread of the effective channel in samples: $L$ equals $\lceil\tau_{\max}/T_s\rceil$ plus a few taps that capture the sinc tails, and the CP must cover it, i.e., $N_{\mathrm{CP}}\geq L$.

Next, the CP is removed by retaining the samples $q=n(M+N_{\mathrm{CP}})+N_{\mathrm{CP}}+k$, $k\in\{0,1,\cdots,M-1\}$, of each OFDM symbol. 
Since $0\leq k''\leq  L-1\leq N_{\mathrm{CP}}$, the delayed sample $q-k''=n(M+N_{\mathrm{CP}})+N_{\mathrm{CP}}+k-k''$ is sample $N_{\mathrm{CP}}+k-k''$ of the CP-extended $n$th OFDM symbol. By~\eqref{eq:ps}, $x[q-k'']=\tilde{x}[N_{\mathrm{CP}}+k-k'',n]$, which by~\eqref{eq:cp} equals $x[(k-k'')_M,n]$.
The DT domain input-output relation is therefore
\begin{equation}
y[k,n]=\sum_{k''=0}^{L-1}h_n[k,k'']\,x\big[(k-k'')_M,n\big]+w[k,n],
\label{eq:dt_io}
\end{equation}
where
\begin{align}
h_n[k,k'']=&\sum_{p=1}^{P}h_p\mathrm{sinc}\!\left(k''-\frac{\tau_p}{T_s}\right)  \nonumber \\
&\times e^{j2\pi\nu_p\left(nT_{\mathrm{CP}}+(N_{\mathrm{CP}}+k)T_s\right)}.
\label{eq:hnkd}
\end{align}
Thus, in the DT domain I/O relation \eqref{eq:dt_io}, the Doppler appears as a phase in \eqref{eq:hnkd} which depends on delay sample $k$ and OFDM symbol $n$. The effective channel $h_n[k,k'']$ therefore changes rapidly across the frame, even though the underlying physical channel parameters $(h_p,\tau_p,\nu_p)$ remain almost constant.  
A receiver operating on $y[k,n]$ has to track a channel that differs at every $(k,n)$, i.e., a rapidly varying channel in TF domain.

These observations motivate a representation in which Doppler, like delay, acts as a shift on the transmitted symbols, so that the channel is described by a kernel that remains approximately fixed over the frame. In the next section, we derive such a representation by transforming y[k,n] to the delay-Doppler (DD) domain.

\begin{figure*}[t!]
    \centering
    \includegraphics[width=\linewidth]{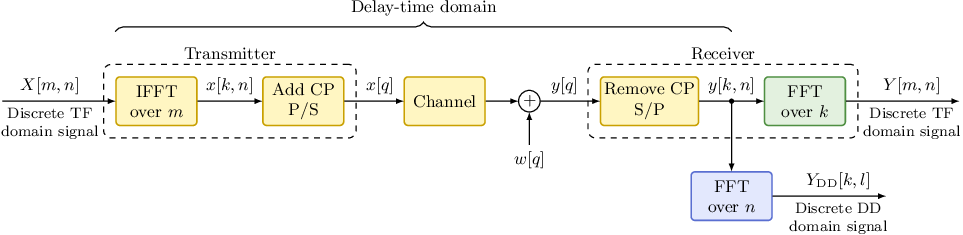}
    \caption{Block diagram of CP-OFDM transceiver}
    \label{fig:CPOFDM}
\end{figure*}

\section{DD domain representation of CP-OFDM}
\label{sec:dd}

Fig.~\ref{fig:CPOFDM} shows the CP-OFDM transceiver with DD-domain processing confined to the receiver, retaining the conventional transmitter. For simplicity, only the discrete processing is shown. In this section, we derive the DD domain input-output (I/O) relation of CP-OFDM for fractional delays and Dopplers. The DD domain received signal is the $N$-point DFT of $y[k,n]$ along the OFDM symbol index $n$~\cite{bello1963},
\begin{equation}
Y_{\mathrm{DD}}[k,l]=\frac{1}{\sqrt{N}}\sum_{n=0}^{N-1}y[k,n]\,e^{-j2\pi\frac{nl}{N}},
\label{eq:ydd}
\end{equation}
where $l\in\{0,1,\cdots,N-1\}$ is the Doppler index. Applying the same DFT to $x[k,n]$ defines the DD domain representation $X_{\mathrm{DD}}[k,l]$ of the transmitted OFDM frame, and its inverse as
\begin{equation}
x[k,n]=\frac{1}{\sqrt{N}}\sum_{l'=0}^{N-1}X_{\mathrm{DD}}[k,l']\,e^{j2\pi\frac{nl'}{N}}.
\label{eq:xdd_inv}
\end{equation}
Note that, the transmitter is unchanged.
\begin{figure*}[!t]
\normalsize
\begin{eqnarray}
Y_{\mathrm{DD}}[k,l]&=&\sum_{k''=0}^{L-1}\sum_{p=1}^{P}h_p\,\mathrm{sinc}\!\left(k''-\frac{\tau_p}{T_s}\right)\sum_{l'=0}^{N-1}X_{\mathrm{DD}}\!\left[(k-k'')_M,l'\right]\frac{1}{N}\sum_{n=0}^{N-1}e^{j2\pi\nu_p\left(nT_{\mathrm{CP}}+(N_{\mathrm{CP}}+k)T_s\right)}e^{j2\pi\frac{n(l'-l)}{N}}\nonumber \\&&+W_{\mathrm{DD}}[k,l]
\label{eq:ydd_sub}
\end{eqnarray}
\vspace*{4pt}
\end{figure*}
Substituting~\eqref{eq:dt_io} into~\eqref{eq:ydd} and simplifying using ~\eqref{eq:xdd_inv} and~\eqref{eq:hnkd} 
gives~\eqref{eq:ydd_sub}. $W_{\mathrm{DD}}[k,l]$ is the DFT of $w[k,n]$ along $n$. Defining
\begin{equation}
a_p[k'']=h_p\,\mathrm{sinc}\!\left(k''-\frac{\tau_p}{T_s}\right)e^{j2\pi\nu_pN_{\mathrm{CP}}T_s}
\label{eq:ap}
\end{equation}
and $l_p=\nu_pNT_{\mathrm{CP}}=\nu_p/\Delta\nu$, where $\Delta\nu=1/(NT_{\mathrm{CP}})$ is the Doppler resolution of the frame, and using them in \eqref{eq:ydd_sub} gives~\eqref{eq:ydd_sum}.
\begin{figure*}[!t]
\vspace{-10mm}
\normalsize
\begin{equation}
Y_{\mathrm{DD}}[k,l]=\sum_{k''=0}^{L-1}\sum_{p=1}^{P}a_p[k'']\,e^{j2\pi\nu_pkT_s}\sum_{l'=0}^{N-1}X_{\mathrm{DD}}\!\left[(k-k'')_M,l'\right]\frac{1}{N}\sum_{n=0}^{N-1}e^{j2\pi\frac{n\left(l_p-(l-l')\right)}{N}}+W_{\mathrm{DD}}[k,l]
\label{eq:ydd_sum}
\end{equation}
\vspace*{4pt}
\end{figure*}
In \eqref{eq:ydd_sum}, the sum over $n$ is the Dirichlet kernel
\begin{equation}
D_N(u)=\frac{1}{N}\sum_{n=0}^{N-1}e^{j\frac{2\pi nu}{N}}=e^{j\pi u\frac{N-1}{N}}\frac{\sin(\pi u)}{N\sin(\pi u/N)}
\label{eq:dirichlet}
\end{equation}
at $u=l_p-(l-l')$. 
\begin{figure*}[!t]
\vspace{-10mm}
\normalsize
\begin{equation}
Y_{\mathrm{DD}}[k,l]=\sum_{k''=0}^{L-1}\sum_{l''=0}^{N-1}h_k[k'',l'']\,X_{\mathrm{DD}}\!\left[(k-k'')_M,(l-l'')_N\right]+W_{\mathrm{DD}}[k,l],~ 
% h_k[k'',l'']=\sum_{p=1}^{P}a_p[k'']\,D_N(l_p-l'')\,e^{j2\pi\nu_pkT_s}
\label{eq:dd_io}
\end{equation}
\begin{equation}
h_k[k'',l'']=\sum_{p=1}^{P}a_p[k'']\,D_N(l_p-l'')\,e^{j2\pi\nu_pkT_s}
\label{eq:dd_io_hk}
\end{equation}
\hrulefill
\vspace*{4pt}
\end{figure*}
Since $D_N(u)$ is $1$ at integer multiples of $N$ and $0$ at all other integers, a path with integer $l_p$ moves each transmitted Doppler component to a single Doppler bin. A path with fractional $l_p$ spreads it over all Doppler bins, with $|D_N(u)|\approx|\sin(\pi u)|/(\pi|u|)$ for $|u|\ll N$. With $l''=l-l'$, and since $X_{\mathrm{DD}}[k,l']$ and $D_N(l_p-l'')$ are both periodic in $l'$ with period $N$, the sum can be taken over $l''\in\{0,\cdots,N-1\}$ with $l'=(l-l'')_N$. This gives the DD domain input-output relation~\eqref{eq:dd_io}, where $h_k[k'',l'']$ is given by \eqref{eq:dd_io_hk} and is referred to as DD domain channel kernel. Observe that, in~\eqref{eq:dd_io}, Doppler appears as a circular shift $l''$ along the Doppler index $l$.
Note that, $h_k[k'',l'']$ depends on the delay index $k$ only through the within-symbol phase $e^{j2\pi\nu_pkT_s}$, $k\in\{0,1,\cdots,M-1\}$. This phase is the Doppler rotation of each path over one OFDM symbol, reaching at most $2\pi\bar{\nu}$ at the end of the symbol.
In this work, we fix the within-symbol phase at its value at the start of each OFDM symbol, $k=0$, where it equals one, for every $k$.
Let $h_{\mathrm{DD}}[k'',l'']$ denote the fixed kernel obtained by setting $k=0$ in \eqref{eq:dd_io_hk} as
\begin{equation}
h_{\mathrm{DD}}[k'',l'']=\sum_{p=1}^{P}a_p[k'']\,D_N(l_p-l'').
\label{eq:h0_dd}
\end{equation}
% Note that $h_{\mathrm{DD}}[k'',l'']$ is same for every delay and Doppler index and is fixed over the frame. 
The DD domaian received signal is then a 2D circular convolution with $h_{\mathrm{DD}}[k'',l'']$ (see \eqref{eq:dd_io0} at the top of next page). 

\begin{figure*}[!t]
\normalsize
\begin{equation}
Y_{\mathrm{DD}}[k,l]\approx\sum_{k''=0}^{L-1}\sum_{l''=0}^{N-1}h_{\mathrm{DD}}[k'',l'']~X_{\mathrm{DD}}\big[(k-k'')_M,(l-l'')_N\big]+W_{\mathrm{DD}}[k,l],
\label{eq:dd_io0}
\end{equation}
\hrulefill
\vspace*{4pt}
\end{figure*}

\begin{figure*}[!t]
\centering
\includegraphics[width=\textwidth]{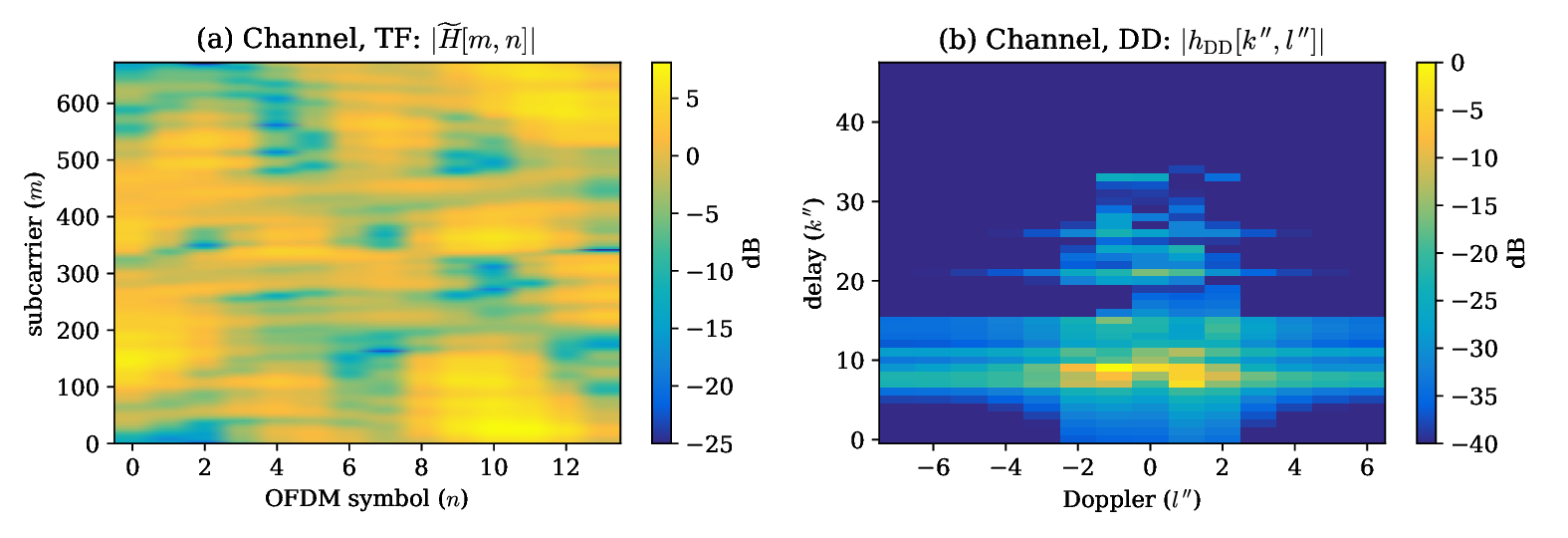}
\caption{Magnitude of one TDL-C channel realization with $\nu_{\max}=1.5$~kHz ($\nu_{\max}/\Delta f=0.1$), (a) in the TF domain, $|\widetilde H[m,n]|$, and (b) in the DD domain, $|h_{\mathrm{DD}}[k'',l'']|$.}
\label{fig:channel_tf_dd}
\end{figure*}

\textbf{\textit{{Note on DD domain channel kernel $h_{\mathrm{DD}}[k'',l'']$}}:}
The kernel is concentrated around the $P$ path locations, its span is set by the delay and Doppler spreads of the channel, and most of its energy lies within a finite window of delay and Doppler shifts. It is spread along delay by the sinc in~\eqref{eq:ap} ($p$th path delay $\tau_p/T_s$ is fractional), and along Doppler by the Dirichlet kernel~\eqref{eq:dirichlet} ($p$th path Doppler $l_p$ is fractional)\footnote{For on-grid delays and Dopplers, each path occupies a single DD tap.}. 
Fig.~\ref{fig:channel_tf_dd} shows the heatmap of the TF and DD domain channels for a TDL-C channel realization with $\nu_{\max}=1.5$~kHz ($l_{\max}\approx1.5$), using the parameters of Sec.~\ref{sec:results} ($M=672$, $N=14$ and $\Delta f=15$~kHz). In the TF domain, the channel $\widetilde H[m,n]$ varies over the whole $M\times N$ grid, with deep fades that move across OFDM symbols. In the DD domain, the same channel is the compact kernel $h_{\mathrm{DD}}[k'',l'']$.
The proposed 2D-RC receiver exploits this fixed and localized structure along the DD dimensions.

\begin{figure*}[t!]
    \centering
    \includegraphics[width=0.95\linewidth]{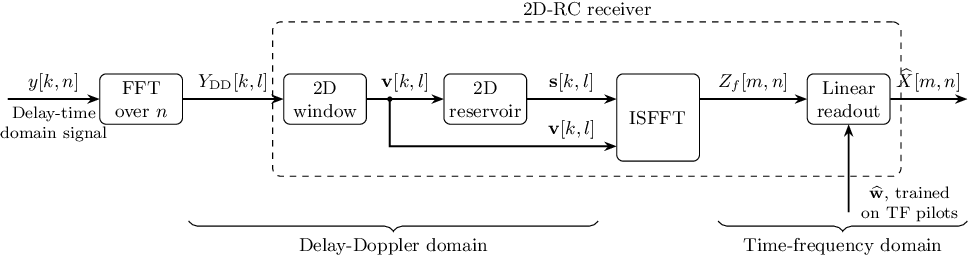}
    \caption{Proposed DD-domain 2D-RC receiver for CP-OFDM.}
    \label{fig:DD_2D_RC}
\end{figure*}

\section{Proposed cross-domain equalization for CP-OFDM using 2D-RC}
\label{sec:eqstruct}
\label{sec:2drc}

In this section, we present the proposed 2D-RC receiver for CP-OFDM. 
We first show that inversion of the DD channel~\eqref{eq:dd_io0} is realized by a 2D circular filter. On the TF grid, where the pilots are located, this filter is equivalent to a weighted sum of the transformed, circularly shifted DD observations, with the filter taps serving as weights.
The 2D-RC performs this operation with a two-sided circular window and a linear readout, augmented by a 2D reservoir, over a finite window whose span along delay and Doppler is then derived. Finally, we describe the pilot-based readout training and analyze the computational complexity.

\subsection{DD-domain inverse filter and its TF domain representation}
\label{sec:ddfilter}

The I/O relation in \eqref{eq:dd_io0} is a 2D circular convolution with the fixed kernel $h_{\mathrm{DD}}[k'',l'']$. 
Since 2D circular convolutions are diagonalized by the 2D DFT, the inverse of the channel is also a 2D circular filter, which recovers $X_{\mathrm{DD}}[k,l]$ as
\begin{align}
\widehat X_{\mathrm{DD}}[k,l]=\sum_{\bar k=0}^{M-1}\sum_{\bar l=0}^{N-1}g[\bar k,\bar l]\,Y_{\mathrm{DD}}\big[(k+\bar k)_M,(l+\bar l)_N\big].
\label{eq:dd_inv}
\end{align}
Since the symbols are embedded in TF domain at transmitter, the estimated TF domain signal is obtained by transforming $\widehat X_{\mathrm{DD}}[k,l]$ to TF domain using inverse symplectic finite Fourier transform (ISFFT), i.e., $\widehat X[m,n]=\mathcal{T}^{-1}\{\widehat X_{\mathrm{DD}}[k,l]\}$ \footnote{$u[m,n]=\frac{1}{\sqrt{MN}}\sum_{k=0}^{M-1}\sum_{l=0}^{N-1}u[k,l]\,e^{-j2\pi\left(\frac{mk}{M}-\frac{nl}{N}\right)}.$} as 
\begin{equation}
% \begin{split}
\label{eq:eq_sym}
\widehat X[m,n]=\sum_{\bar k=0}^{M-1}\sum_{\bar l=0}^{N-1}g[\bar k,\bar l]\,Y^{(\bar k,\bar l)}[m,n],
\end{equation}
where 
\begin{eqnarray}
    Y^{(\bar k,\bar l)}[m,n]&=&\mathcal T^{-1}\{Y_{\mathrm{DD}}[(k+\bar k)_M,(l+\bar l)_N]\},\nonumber \\
&=&e^{j2\pi\left(\frac{m\bar k}{M}-\frac{n\bar l}{N}\right)}Y[m,n].
\label{eq:dd_tf}
\end{eqnarray}
Observe from \eqref{eq:eq_sym} that the equalized TF symbols are a linear combination of the TF images of the shifted DD signals, with the inverse filter coefficients as the weights.
Note that the inverse filter coefficients $g[\bar k,\bar l]$ are independent of DD bin index $[k,l]$.
Thus a single set of DD coefficients, fixed over the frame, produces an equalizer.

\subsection{2D-RC neural receiver for CP-OFDM}
\label{sec:rc}
\label{sec:reservoir}

The 2D-RC receiver in Fig.~\ref{fig:DD_2D_RC} performs~\eqref{eq:eq_sym} and \eqref{eq:dd_tf}. After CP removal, the DT samples are transformed to the DD domain by~\eqref{eq:ydd}. Based on the delay spread and Doppler spread of the channel, a DD domain window $\mathcal W=\mathcal D\times\mathcal L$ is defined, in which $\mathcal D$ and $\mathcal L$ contain $M_w$ consecutive delay shifts and $N_w$ consecutive Doppler shifts, respectively. Section~\ref{sec:window} discusses the choice of $\mathcal L$ and $\mathcal D$.
Around each DD bin $[k,l]$, a two-sided circular window collects the observations
\begin{equation}
v_{\bar k,\bar l}[k,l]=Y_{\mathrm{DD}}\big[(k+\bar k)_M,(l+\bar l)_N\big],
\label{eq:window}
\end{equation}
where $(\bar k,\bar l)\in\mathcal W$.
% is a DD domain window, in which $\mathcal D$ and $\mathcal L$ contain $M_w$ consecutive delay shifts and $N_w$ consecutive Doppler shifts, respectively. 
The $M_wN_w$ observations are stacked in the window vector $\mathbf v[k,l]$. The window vector drives a reservoir having $N_r$ neurons with complex state $\mathbf s[k,l]\in\mathbb C^{N_r}$ as~\cite{xu_2drc_otfs}
\begin{equation}
\begin{aligned}
\mathbf s[k,l]=\tanh\big(
&\mathbf W_{\mathrm{in}}\mathbf v[k,l]
+\mathbf W_{10}\mathbf s[k-1,l]\\
+&\mathbf W_{01}\mathbf s[k,l-1]
+\mathbf W_{11}\mathbf s[k-1,l-1]\big),
\end{aligned}
\label{eq:reservoir}
\end{equation}
where $\tanh(\cdot)$ acts separately on real and imaginary parts of the complex argument, $\mathbf W_{\mathrm{in}}\in\mathbb C^{N_r\times M_wN_w}$, and $\mathbf W_{10},\mathbf W_{01},\mathbf W_{11}\in\mathbb C^{N_r\times N_r}$ propagate states along delay, Doppler, and the diagonal, respectively. These matrices are randomly generated and fixed~\cite{xu_2drc_otfs}. The feature vector $\mathbf z[k,l]=[\mathbf v^T[k,l],\mathbf s^T[k,l]]^T\in\mathbb C^F$, $F=M_wN_w+N_r$, combines the windowed observations and the reservoir states. $\mathbf z[k,l]$ is transformed to the TF domain and combined by a shared linear readout is obtained as,
\begin{eqnarray}
Z_f[m,n]&=&\mathcal T^{-1}\{z_f[k,l]\},\nonumber \\
\widehat X[m,n]&=&\sum_{f=1}^{F}w_f\,Z_f[m,n],
\label{eq:readout}
\end{eqnarray}
where $z_f[k,l]$, $f\in \{1,2,\cdots,F\}$ is the $f$th element of $\mathbf z[k,l]$ and $w_f$ is weight associated with $f$th element. Alternately, \eqref{eq:readout} can be written as
\begin{equation}
\widehat X[m,n]=\hspace{-2mm}\sum_{(\bar k,\bar l)\in\mathcal W}\hspace{-2mm}w[\bar k,\bar l]\,Y^{(\bar k,\bar l)}[m,n]+\sum_{r=1}^{N_r}b_r\,S_r[m,n],
\label{eq:eq_trunc}
\end{equation}
where 
\begin{equation}
w_f=\begin{cases}
w[\bar k,\bar l], & f\in\{1,\cdots,M_wN_w\},\\
b_r, & f=M_wN_w+r,\ r=1,\cdots,N_r,
\end{cases}
\label{eq:wf}
\end{equation}
where $s_r[k,l]$ is the $r$th element of $\mathbf s[k,l]$, $S_r[m,n]=\mathcal T^{-1}\{s_r[k,l]\}$, and $r\in\{1,2,\cdots, N_r\}$. The first term is~\eqref{eq:dd_tf} with the inverse filter coefficients $g[\bar k,\bar l]$ replaced by the readout weights $w[\bar k,\bar l]$, and with the shifts restricted to $\mathcal W$. The window weights of the readout thus take the place of the inverse filter coefficients within the window, and the reservoir states augment them with nonlinear features. 

\subsection{DD-Domain Window Span}
\label{sec:window}

From~\eqref{eq:dd_io0}, each transmitted symbol $X_{\mathrm{DD}}[k,l]$ contributes to the received bins $[(k+k'')_M,(l+l'')_N]$, with weights $h_{\mathrm{DD}}[k'',l'']$. The significant support of the channel kernel therefore identifies the received observations that contain the symbol $X_{\mathrm{DD}}[k,l]$. Circular shifts by the corresponding offsets align these observations at $[k,l]$, where they are collected by the window in~\eqref{eq:window}. We use the channel delay and Doppler spreads to select a finite window $\mathcal W=\mathcal D\times\mathcal L$. This window is used for both pilot-based training and data detection.

\emph{1) Delay span:} Along delay, path $p$ is spread by $\mathrm{sinc}(k''-\tau_p/T_s)$ in~\eqref{eq:ap}, which decays on both sides of $\tau_p/T_s$. The energy of $X_{\mathrm{DD}}[k,l]$ is therefore spread over the bins on both sides of the path delays $0\leq\tau_p/T_s\leq\tau_{\max}/T_s$ ahead of $k$. The window spans both sides accordingly, with the positive side extending up to the CP length:
\begin{equation}
\mathcal D=\{-L_\tau,\cdots,N_{\mathrm{CP}}\},\qquad L_\tau=\left\lceil\frac{\tau_{\max}}{T_s}\right\rceil,
\label{eq:delay_win}
\end{equation}
and $M_w=L_\tau+N_{\mathrm{CP}}+1$.

\emph{2) Doppler span:} From~\eqref{eq:dirichlet}, a path with normalized Doppler $l_p$ distributes its energy across Doppler bins according to $|D_N(l_p-l'')|^2$ (see \eqref{eq:h0_dd}), whose sum over the $N$ bins is one. We select the Doppler span to retain at least a fraction $1-\delta$ of this energy for every path, where $\delta\in(0,1)$ is the tolerated leakage fraction. Write $l_p=\lfloor l_p\rceil+\epsilon_p$, where $\lfloor\cdot\rceil$ denotes nearest-integer rounding, so that $|\epsilon_p|\leq\epsilon_{\max}\triangleq\min(l_{\max},1/2)$(when $l_{\max}<1/2$, $\lfloor l_p\rceil=0$ and $\epsilon_p=l_p$). For $|l_p|\leq l_{\max}$, the window
\begin{equation}
\begin{split}
\mathcal L_a
&=\{-(\lfloor l_{\max}\rceil+a),\ldots,\lfloor l_{\max}\rceil+a\},\\
N_w
&=2(\lfloor l_{\max}\rceil+a)+1\leq N
\end{split}
\label{eq:La}
\end{equation}
contains the nearest Doppler bin of every path and a margin of $a\geq0$ bins on either side. The margin is chosen to meet the retained-energy criterion.

\textbf{\textit{Choice of $a$}:} Let $\eta_N(a)$ denote the smallest fraction of a path's Doppler energy retained in $\mathcal L_a$ over all fractional Dopplers $|\epsilon_p|\leq\epsilon_{\max}$ in the Dirichlet kernel $D_N$. From~\eqref{eq:dirichlet},
\begin{equation}
\eta_N(a)=\min_{|\epsilon|\leq\epsilon_{\max}}\sum_{i=-a}^{a}|D_N(\epsilon-i)|^2.
\label{eq:eta}
\end{equation}
For a fixed $\delta$, $a$ is chosen as the smallest value with $\eta_N(a)\geq1-\delta$~\footnote{For $\delta=0.02$, and $l_{\max}=\bar{\nu}N(1+N_{\mathrm{CP}}/M)$, for the two normalized Dopplers considered in Sec.~\ref{sec:results}, we get the following windows. For $\bar{\nu}=0.01$ ($\nu_{\max}=150$~Hz), $l_{\max}\approx0.150<1/2$, so $\epsilon_{\max}\approx0.150$ and $\eta_{14}(a)\approx0.929$, $0.974$ and $0.985$ for $a=0,1$ and $2$, respectively. Hence $a=2$ and $\mathcal L=\{-2,\cdots,2\}$ with $N_w=5$. For $\bar{\nu}=0.1$ ($\nu_{\max}=1.5$~kHz), $l_{\max}\approx1.498$, so $\epsilon_{\max}=1/2$ and $\eta_{14}(a)\approx0.861$, $0.926$, $0.954$, $0.971$ and $0.984$ for $a=1,\ldots,5$, respectively. Hence $a=5$ and $\mathcal L=\{-6,\cdots,6\}$ with $N_w=13$.}.

\subsection{Pilot-based readout training}
\label{sec:readout}

For the TF pilot set $\mathcal P$, we construct $\mathbf A\in\mathbb C^{|\mathcal P|\times F}$ with one row $[Z_1[m_p,n_p],\cdots,Z_F[m_p,n_p]]$ per pilot position $(m_p,n_p)\in\mathcal P$. With the known pilot symbols collected in $\mathbf x_{\mathcal P}$, the readout weights $\mathbf w=[w_1,\cdots,w_F]^T$ are learned once per frame as
\begin{equation}
\widehat{\mathbf w}=(\mathbf A^H\mathbf A+\lambda\mathbf I)^{-1}\mathbf A^H\mathbf x_{\mathcal P},~\lambda=\rho\,\frac{\mathrm{tr}(\mathbf A^H\mathbf A)}{F},
\label{eq:ls}
\end{equation}
where $\rho>0$ controls the regularization. 
From~\eqref{eq:eq_trunc}, the window weights of the fit form the best inverse filter, in the least-squares sense over the pilots, that uses only the shifts in $\mathcal W$.
% From~\eqref{eq:eq_trunc}, the window weights of the fit approach the inverse filter coefficients $g[\bar k,\bar l]$, $(\bar k,\bar l)\in\mathcal W$. 
The trained readout is applied to all TF resource elements, followed by minimum-distance decisions on the data symbols.

\subsection{Computational complexity}
\label{sec:complexity}

The complexity of the proposed receiver arises from the DT-to-DD transformation of the received signal, the reservoir processing, the DD-to-TF transformation of the features, and the linear readout. The transformation of the received samples to the DD domain in~\eqref{eq:ydd} involves $M$ $N$-point FFTs, which incurs a complexity of $\mathcal O(MN\log N)$. The window in~\eqref{eq:window} is formed by circular shifts of $Y_{\mathrm{DD}}$ and requires no arithmetic operations. The reservoir update in~\eqref{eq:reservoir} involves $N_rM_wN_w$ multiplications for the input and $3N_r^2$ for the recurrence at each of the $MN$ DD bins, which incurs a complexity of $\mathcal O(MNN_r(M_wN_w+3N_r))$. The transformation of the $F$ feature grids to the TF domain in~\eqref{eq:readout} incurs a complexity of $\mathcal O(FMN\log(MN))$. The readout training in~\eqref{eq:ls} involves computing $\mathbf A^H\mathbf A$ from the $|\mathcal P|$ pilots and inverting an $F\times F$ matrix, which incurs a complexity of $\mathcal O(|\mathcal P|F^2+F^3)$. The readout application at the $MN$ resource elements incurs a complexity of $\mathcal O(FMN)$. The overall complexity therefore scales linearly with $MN$, up to the logarithmic factor, and quadratically with $F$, and it is dominated by the computation of $\mathbf A^H\mathbf A$ since $|\mathcal P|>F$. 
The numbers of real multiplications and additions of the receivers are listed in Table~\ref{tab:complexity}.

\begin{table}[t]
\centering
\caption{System parameters}
\label{tab:params}
\footnotesize
\setlength{\tabcolsep}{3pt}
\begin{tabular}{@{}lp{0.52\columnwidth}@{}}
\hline
Parameter & Value \\
\hline
Bandwidth $B$ & 10.08~MHz ($T_s=99.2$~ns) \\
Subcarrier spacing $\Delta f$ & 15~kHz \\
Subcarriers (Delay bins) $M$ & 672 ($=12\times56$) \\
Symbols (Doppler bins)  $N$ & 14 \\
CP length $N_{\mathrm{CP}}$ & 47 samples \\
Modulation & 4-QAM \\
Channel & 3GPP TDL-C, DS = 300 ns\\
Doppler & Jakes, $\bar{\nu}=0.01$ and $0.1$ \\
Maximum Doppler $\nu_{\max}$ & 150 Hz and 1.5 kHz \\
Reservoir & $N_r=5$ neurons, spectral radius 0.3, fraction of zero recurrent weights 0.5, tanh activation function\\
\hline
\end{tabular}
\end{table}

\section{Results and discussions}
\label{sec:results}

In this section, we present the performance of the proposed cross-domain 2D-RC receiver. We consider an OFDM system with $M=672$ ($56$ resource blocks of $12$ subcarriers each~\cite{3gpp36211}), $N=14$, bandwidth $B=10.08$~MHz and subcarrier spacing $\Delta f=15$~kHz. The symbols are drawn from a 4-QAM constellation. We consider the 3GPP TDL-C channel~\cite{3gpp38901} with a delay spread (DS) of $300$~ns. Both low- and high-mobility scenarios are simulated, with maximum Doppler $\nu_{\max}=150$~Hz and $1.5$~kHz, respectively. At a carrier frequency of $3.5$~GHz~\cite{3gpp38101_1,jere_xai_rc}, these correspond to speeds of approximately $46$ and $463$~km/h and to $\bar{\nu}=0.01$ and $0.1$. The simulation parameters are listed in Table~\ref{tab:params}.

Pilots are known modulation symbols used by the receiver to estimate the channel. In this work, the TF pilots follow the scattered pattern used in LTE and DVB-T~\cite{3gpp36211,etsi300744,coleri2002}. Pilots are placed on every $s$th subcarrier, with a cyclic shift of one subcarrier between consecutive OFDM symbols. We choose the number of pilots so that $|\mathcal P|\geq M_wN_w+N_r$, and use $M/s\geq M_w$ as a conservative spacing criterion, giving
\begin{equation}
s=\left\lfloor\frac{M}{M_w}\right\rfloor.
\label{eq:spacing}
\end{equation}

The delay and Doppler windows are set as discussed in Sec.~\ref{sec:window}. The delay window is $\mathcal D=\{-27,\dots,47\}$ ($M_w=75$), and the Doppler window is set at each normalized Doppler by the retained-energy criterion with $\delta=0.02$, which gives $N_w=5$ at $\bar{\nu}=0.01$ and $N_w=13$ at $\bar{\nu}=0.1$. The reservoir contains $N_r=5$ neurons, with spectral radius $0.3$ and sparsity $0.5$. The resulting $F=M_wN_w+N_r$ complex readout weights, $380$ at $\bar{\nu}=0.01$ and $980$ at $\bar{\nu}=0.1$, are trained once per frame using~\eqref{eq:ls}, with $\rho=10^{-2}$. Equation~\eqref{eq:spacing} gives $s=8$, which corresponds to $1176$ pilots per frame and $12.5\%$ overhead, so that $|\mathcal P|>F$ at both Dopplers.

The proposed receiver is compared with practical pilot-based receivers and a perfect-CSI reference. The first is the industry-standard one-tap MMSE equalizer. It uses LS channel estimates at the pilots, followed by 2D linear interpolation over the TF grid. It uses the same pilots as the proposed receiver, and hence the same $12.5\%$ overhead. The second is \textcolor{black}{the windowed echo state network (WESN) 1D-RC receiver of~\cite{zhou_wesn}\footnote{Simulated for SISO-OFDM setting using the publicly available code at \url{https://github.com/lingjialiuvt/Windowed-ESN-for-MIMO-OFDM}.}. Like the proposed receiver, it trains only a linear readout from pilots, with randomly generated and fixed input and reservoir weights. It uses $N_n^{1D}=16$ neurons with spectral radius $0.5$, sparsity $0.4$ and input scaling $0.8$ in training, and a buffer length $W_b=128$, giving $W_{1D}=N_n^{1D}+2W_b=272$ real readout features. The readout is trained by least squares on the time-domain samples, including the CP, of $N_p=2$ block pilot OFDM symbols at the start of the frame, giving $14.3\%$ overhead, with the output delay selected from $|FL|=8$ forget lengths spanning $40$--$75$ samples, and it is applied to the remaining $N-N_p$ symbols of the frame.}

\subsection{BER performance as a function of SNR}
\label{sec:ber_lm}
\begin{figure}
\label{fig:proposed_rx}
\subfloat[$\bar{\nu}=0.01$]{\includegraphics[width=0.49\linewidth]{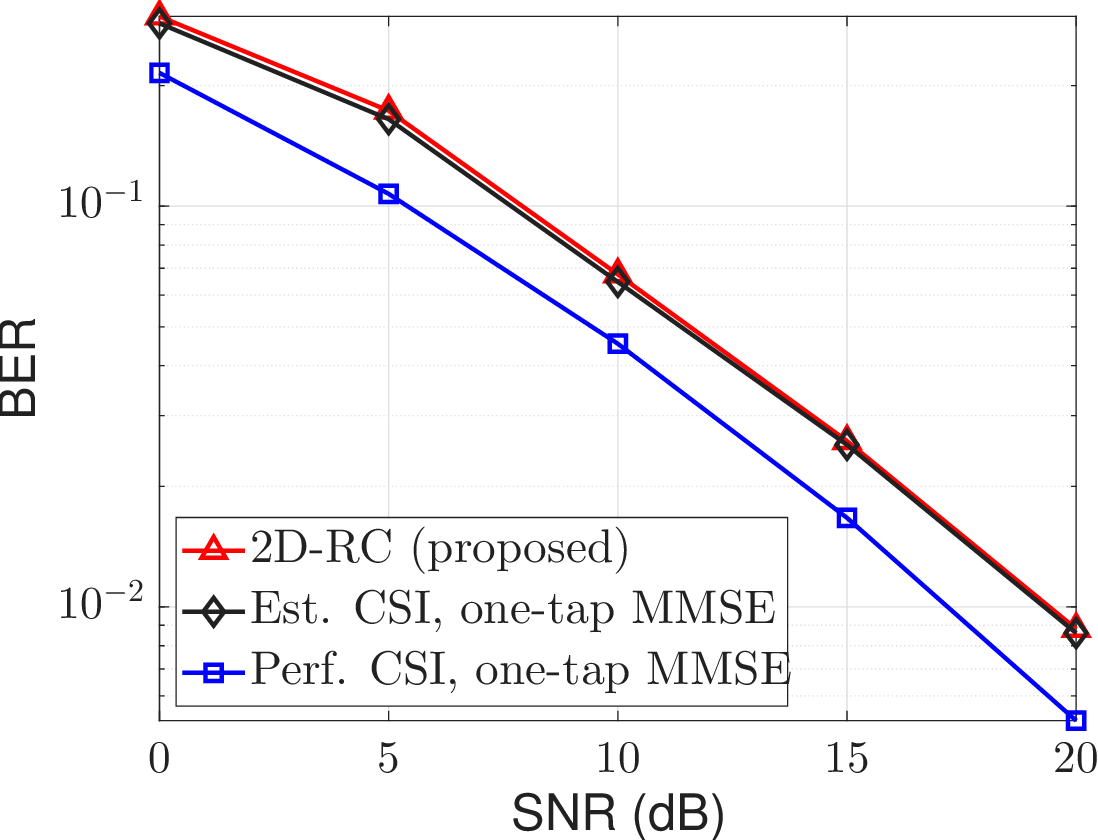}
\label{fig:ber_snr_0.01}
\hspace{0mm}}
\subfloat[$\bar{\nu}=0.1$]{\includegraphics[width=0.49\linewidth]{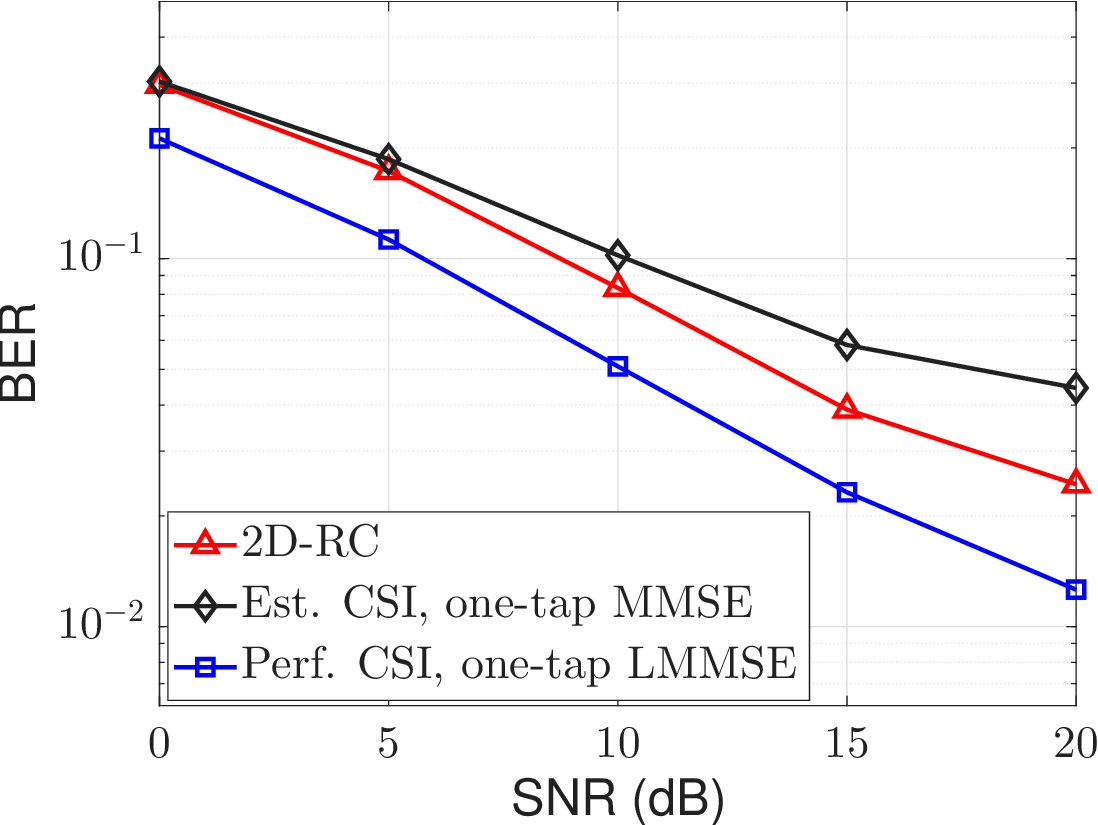}
\label{fig:ber_snr_0.1}}
\caption{\textcolor{black}{BER performance as a function of SNR for TDL-C.}}
\end{figure}

Figures \ref{fig:ber_snr_0.01} and \ref{fig:ber_snr_0.1} shows the performance of the proposed receiver as a function of signal to noise ratio (SNR) at low-mobility ($\bar\nu=0.01$) and high mobility ($\bar\nu=0.1$), respectively. At low mobility (see Fig.~\ref{fig:ber_snr_0.01}), the performance of the proposed receiver is on par with that of the performance obtained using one-tap MMSE with estimated channel state information (CSI).
At high mobility (see FIg.~\ref{fig:ber_snr_0.1}), the performance of the proposed receiver is superior to that obtained using the one-tap MMSE receiver with estimated CSI. This gain is attributed to the ability of the proposed receiver to track the Doppler induced phase changes across OFDM symbols.

\subsection{BER performance as a function of normalized Doppler $\bar{\nu}=\frac{\nu_{\max}}{\Delta f}$}

\begin{figure}[!t]
\centering
\includegraphics[width=\linewidth]{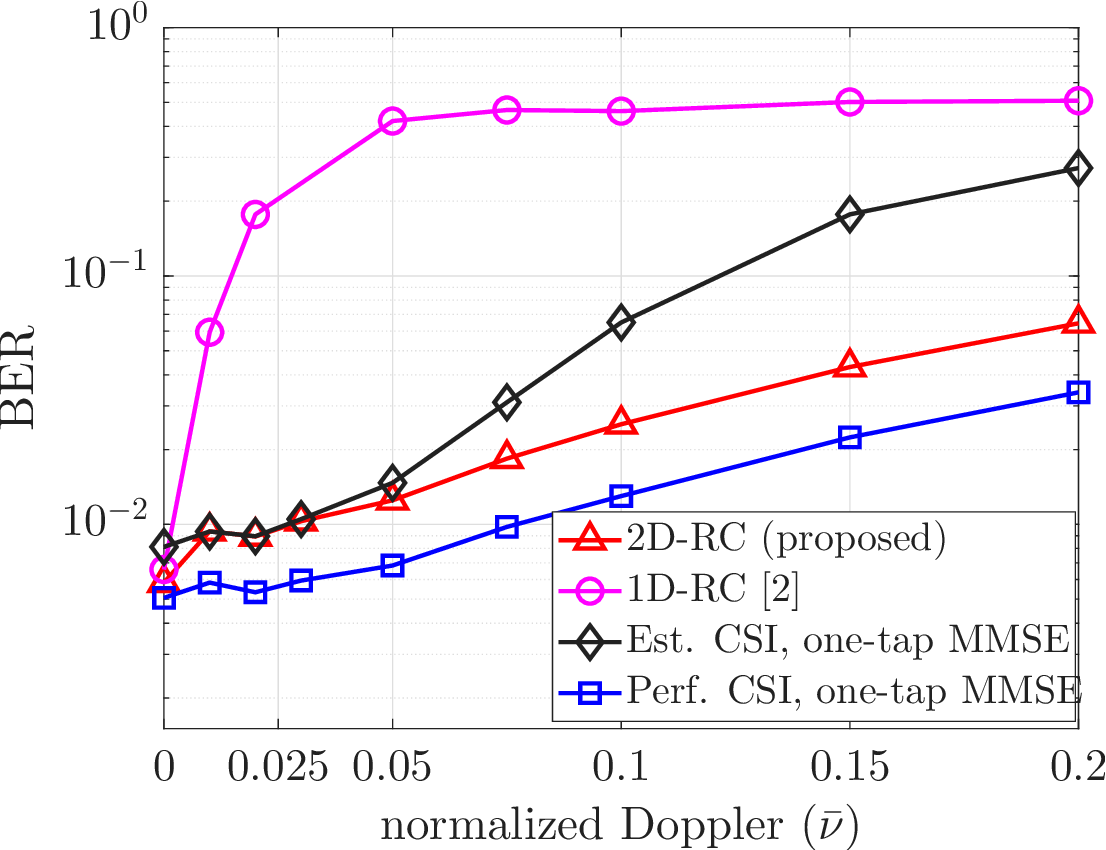}
\caption{BER as a function of normalized Doppler at $20$~dB for TDL-C.}
\label{fig:ber_doppler}
\end{figure}

Fig.~\ref{fig:ber_doppler} shows the BER performance as a function of normalized Doppler ($\bar{\nu}$) at $20$~dB. 
The normalized Doppler varies from 0 Hz (0 kmph) to 3 kHz (926 kmph). 
The performance of the proposed receiver is compared with that of the 1D-RC \cite{zhou_wesn}, one-tap MMSE with estimated CSI, and one-tap MMSE with perfect CSI. 
It is observed that the proposed receiver performs superior to 1D-RC across all Dopplers, owing to its DD domain processing and Doppler induced phase tracking. The performance of the proposed receiver is on par with that of one-tap MMSE with estimated CSI up to a normalized Doppler of $\bar\nu=0.02$. Beyond this Doppler, the performance of the one-tap MMSE with estimated CSI degraded consistently across Dopplers, while that of the proposed receiver is parallel to that with one-tap MMSE with perfect CSI.

\begin{table*}[!t]
\centering
\footnotesize
\setlength{\tabcolsep}{3pt}
\renewcommand{\arraystretch}{1.2}
\caption{Complexity of the receivers per frame.}
\label{tab:complexity}
\begin{tabular}{|c|c|c|c|}
\hline
Receiver & Number of real multiplications & Number of real additions & \makecell{Parameters in\\Table~\ref{tab:params}}\\
\hline
\makecell{One-tap\\MMSE} & $2MN\log_2M+15MN+4|\mathcal P|$ & $3MN\log_2M+8MN+2|\mathcal P|$ & $6.6525\times10^{5}$\\
\hline
1D-RC~\cite{zhou_wesn} & \makecell{$|FL|\big[N_p(M+N_{\mathrm{CP}})W_{1D}$\\$\times(N_n^{1D}+2+3W_{1D})+11W_{1D}^3\big]$\\$+(N-N_p)(M+N_{\mathrm{CP}})(N_n^{1D}+2)W_{1D}$\\$+2(N-N_p)M\log_2M$} & \makecell{$|FL|\big[N_p(M+N_{\mathrm{CP}})W_{1D}$\\$\times(N_n^{1D}+2+3W_{1D})+11W_{1D}^3\big]$\\$+(N-N_p)(M+N_{\mathrm{CP}})(N_n^{1D}+2)W_{1D}$\\$+3(N-N_p)M\log_2M$} & $8.8459\times10^{9}$\\
\hline
\makecell{Proposed\\2D-RC} & \makecell{$2MN\log_2N+4MNN_r(M_wN_w+3N_r)$\\$+2FMN\log_2(MN)+2|\mathcal P|F(F+3)$\\$+\tfrac23F^3+4F^2+4FMN$} & \makecell{$3MN\log_2N+MNN_r(4M_wN_w+12N_r-2)$\\$+3FMN\log_2(MN)$\\$+(2|\mathcal P|-1)F(F+3)+\tfrac23F^3$\\$+4F^2+2F-1+(4F-2)MN$} & \makecell{$1.1702\times10^{9}$\\($\bar{\nu}=0.01$)\\[2pt]$6.8481\times10^{9}$\\($\bar{\nu}=0.1$)}\\
\hline
\end{tabular}
\end{table*}

\subsection{Complexity}
\label{sec:complexity_res}

Table~\ref{tab:complexity} presents the complexity of the receivers in terms of the number of real multiplications and additions involved. For the specific parameter values in Table~\ref{tab:params}, the resultant complexities of the one-tap MMSE and 1D-RC receivers are $6.6525\times10^{5}$ and $8.8459\times10^{9}$ real operations per frame, respectively. \textcolor{black}{The complexity of the proposed 2D-RC receiver depends on the Doppler span $N_w$, which grows with the Doppler. It is $1.1702\times10^{9}$ real operations per frame at $\bar{\nu}=0.01$ ($N_w=5$, $F=380$) and $6.8481\times10^{9}$ at $\bar{\nu}=0.1$ ($N_w=13$, $F=980$), which are about $7.6$ and $1.3$ times lower than that of the 1D-RC receiver~\cite{zhou_wesn}, respectively. The proposed receiver therefore outperforms the 1D-RC receiver as the Doppler increases at a lower complexity,} making it attractive from both performance and complexity perspectives.

\section{Conclusion}
\label{conclusion}

In this paper, we proposed cross-domain equalization for CP-OFDM using 2D-RC, in which features are extracted in the DD domain and the readout is trained on TF pilots. Since the DD representation of the channel remains approximately fixed over a frame, a single readout trained once per frame equalizes the entire frame without explicit channel estimation or decision feedback. Two-sided circular windowing along delay and Doppler aligns the features directly with the target DD bin, with the Doppler span guided by a fractional-Doppler energy bound. Simulations over the 3GPP TDL-C channel showed that the proposed receiver performs on par with the one-tap MMSE receiver at low Doppler and \textcolor{black}{outperforms it with a gain that grows as the Doppler increases}. 
Under the same pilot-only training, the proposed receiver also outperforms the time-domain 1D-RC receiver~\cite{zhou_wesn} as the Doppler increases, with \textcolor{black}{a lower complexity}.

\balance

\bibliographystyle{IEEEtran}
\bibliography{bib}

\end{document}